\documentclass[twocolumn, tighten]{aastex631}
\shorttitle{The 86 GHz ring-like structure across six years}
\shortauthors{Lee et al.}

\usepackage{booktabs}
\usepackage{multirow}
\usepackage{graphicx}
\usepackage{amsmath}

\begin{document}
\raggedbottom

\title{The 86 GHz Ring-like Structure in M87 across Six Years of Global Millimeter VLBI Observations}

\author[0009-0003-2122-9437]{Deokhyeong Lee}
\affiliation{Department of Physics, Ulsan National Institute of Science and Technology, 50 UNIST-gil, Eonyang-eup, Ulju-gun, Ulsan, 44919, Republic of Korea}

\author[0000-0001-8229-7183]{Jae-Young Kim}
\affiliation{Department of Physics, Ulsan National Institute of Science and Technology, 50 UNIST-gil, Eonyang-eup, Ulju-gun, Ulsan, 44919, Republic of Korea}
\correspondingauthor{Jae-Young Kim}
\email{jaeyoungkim@unist.ac.kr}

\author[0000-0002-7692-7967]{Ru-Sen Lu}
\affiliation{Shanghai Astronomical Observatory, Chinese Academy of Sciences, Shanghai 200030, P. R. China}
\affiliation{Key Laboratory of Radio Astronomy and Technology, Chinese Academy of Sciences, A20 Datun Road, Chaoyang District, Beijing 100101, P. R. China}
\affiliation{Max-Planck-Institut für Radioastronomie, Auf dem Hügel 69, D-53121 Bonn, Germany}

\author[0000-0002-1827-1656]{Christian M. Fromm}
\affiliation{Institut für Theoretische Physik und Astrophysik, Universität Würzburg, Emil-Fischer-Str. 31, D-97074 Würzburg, Germany}
\affiliation{Institut für Theoretische Physik, Goethe Universität, Max-von-Laue-Str. 1, D-60438 Frankfurt, Germany}

\author[0000-0001-6558-9053]{Jongho Park}
\affiliation{School of Space Research, Kyung Hee University, 1732, Deogyeong-daero, Giheung-gu, Yongin-si, Gyeonggi-do 17104, Republic of Korea}
\affiliation{G-LAMP NEXUS Institute, Kyung Hee University, Yongin, 17104, Republic of Korea}
\affiliation{Institute of Astronomy and Astrophysics, Academia Sinica, P.O. Box 23-141, Taipei 10617, Taiwan, R. O. C.}

\author[0000-0002-4892-9586]{Thomas P. Krichbaum}
\affiliation{Max-Planck-Institut für Radioastronomie, Auf dem Hügel 69, D-53121 Bonn, Germany}

\begin{abstract}
The 86\,GHz ring-like structure surrounding the black hole in M87 was found to be substantially larger in diameter than the $\sim42\,\mu$as ring observed at 230\,GHz, suggesting that its morphology is strongly influenced by the emitting and absorbing plasma at the jet base. Whether this larger structure is persistent or associated with transient changes in the plasma has remained unclear. We analyze five selected global 86\,GHz very-long-baseline interferometry (VLBI) observations of M87 obtained between 2014 and 2020 using visibility amplitudes, closure phases, and geometric modeling. All five epochs show a visibility-amplitude minimum at $\sim1.8$--$2.4\,{\rm G}\lambda$, followed by a rise of the correlated flux density on longer baselines, and nonzero closure phases on triangles containing the longest baselines. These signatures indicate non-Gaussian compact structure. In the epochs observed with the Global Millimeter VLBI Array (GMVA) alone, however, the long baselines are sparse and east--west oriented, lacking resolution in the north--south direction, which limits the constrainable structural detail. We therefore assume a ring-like geometry, as resolved in the 2018 observation, and fit thin-ring and uniform-disk models as limiting radial brightness distributions. These models recover broadly consistent diameters across the observations. Combining all epochs, the thin-ring model yields a characteristic diameter of $70.7^{+1.9}_{-1.8}\,({\rm stat.})\pm5\,({\rm sys.})\,\mu$as at 95\% confidence. Its systematically larger size relative to the 230\,GHz ring therefore provides a long-term constraint on synchrotron opacity, magnetic flux, and electron heating and acceleration near the black hole in M87. 
\end{abstract}


\section{Introduction} \label{sec:intro}
Understanding how matter accretes onto supermassive black holes (SMBHs) and powers relativistic jets remains one of the central problems in modern astrophysics. Leading theoretical models invoke large-scale magnetic fields to extract energy from black hole rotation \citep{BZ1977} or from the rotating accretion flow \citep{BP1982}, linking jet formation to the magnetic structure and dynamics of the innermost plasma \citep{Blandford2019}. Spatially resolving the accretion flow and jet-launching region therefore provides a direct means of testing these models. Very-long-baseline interferometry (VLBI) at millimeter wavelengths provides the necessary angular resolution, which for M87 reaches approximately $50\,\mu$as at 86\,GHz (e.g., \citealt{Kim2018}) and $20\,\mu$as at 230\,GHz \citep{EHT2019a,EHT2019b}. Observations at multiple frequencies provide complementary spectral constraints because synchrotron emission and absorption vary with frequency, changing which parts of the accretion flow and jet are visible and how their emission is shaped by gravitational lensing (\citealt{Lu2023,palumbo24}; \citealt{Fromm2026}).

Among nearby active galactic nuclei (AGNs), M87 is an ideal laboratory for horizon-scale VLBI studies owing to its proximity (distance $\sim16.7\,$Mpc; \citealt{Blakeslee2009}), large SMBH mass ($M_{\rm BH}\approx6.2\times10^{9}M_{\odot}$, scaled from \citealt{Gebhardt2011} to this distance), and bright relativistic jet \citep{Kovalev2007,Walker2018,Kim2018,Kim2023}. At this distance, 1\,mas corresponds to $\sim0.08\,$pc, or approximately 140 Schwarzschild radii ($R_{\rm sch}=2GM_{\rm BH}/c^{2}$) for this mass. Early 230\,GHz VLBI observations resolved the compact emission near the black hole \citep{Doeleman2012,Akiyama2015}, and the Event Horizon Telescope (EHT) subsequently imaged an asymmetric emission ring with a diameter of approximately $42\,\mu$as using its 2017 observations, surrounding a central brightness depression consistent with the black hole shadow \citep{EHT2019a,EHT2019b,EHT2019c,EHT2019d,EHT2019e,EHT2019f}. Multi-epoch studies have since established that the characteristic 230\,GHz ring diameter remains approximately stable in time, despite changes in its azimuthal brightness distribution \citep{Wielgus2020,EHT2024,EHT2025}. At 86\,GHz, the 2018 observations with the Global Millimeter VLBI Array (GMVA), including the phased Atacama Large Millimeter/submillimeter Array (ALMA) and the Greenland Telescope (GLT), resolved a ring-like structure connected to the base of the limb-brightened jet \citep{Lu2023}. Its measured diameter of $64^{+4}_{-8}\,\mu$as is approximately 50\% larger than the ring observed at 230\,GHz. This difference indicates that emission and absorption effects from the surrounding plasma contribute substantially to the apparent size of the 86\,GHz structure, in addition to gravitational lensing \citep{Lu2023}.

General relativistic magnetohydrodynamic (GRMHD) simulations coupled with radiative transfer calculations provide a framework for interpreting this frequency-dependent morphology \citep{Lu2023,palumbo24,Saiz2026}. The predicted 86\,GHz ring size and thickness depend on synchrotron opacity, the magnetic field configuration, and the prescription for electron heating and acceleration, including the spatial distribution of nonthermal particles \citep{Davelaar2019,palumbo24,Saiz2026}. In particular, \citet{Saiz2026} showed that magnetic flux eruptions in a magnetically arrested disk (MAD) can increase the apparent 86\,GHz ring diameter while leaving the corresponding 230\,GHz diameter comparatively stable. The temporal behavior of the ring therefore provides an additional constraint on the magnetic and radiative processes operating near the disk--jet interface.

\begin{figure*}[!ht]
\centering
\includegraphics[width=1.0\textwidth]{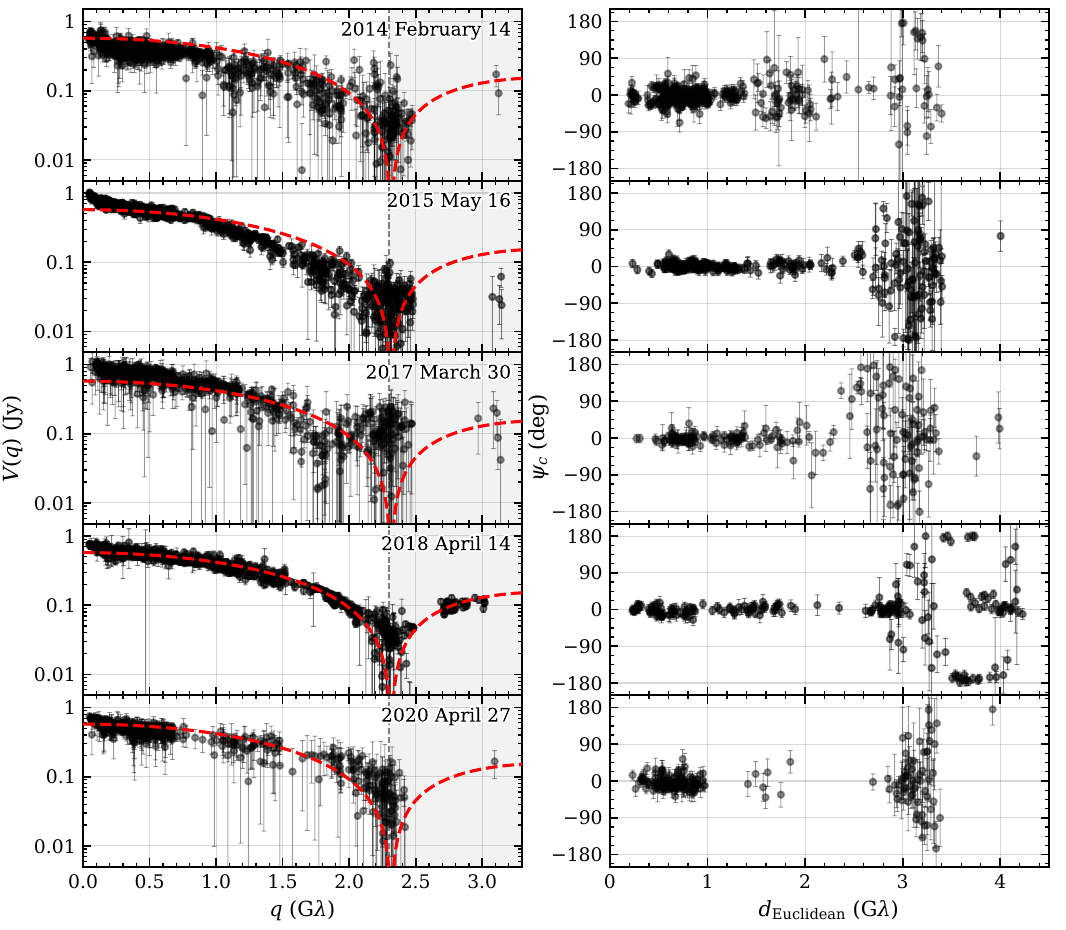}
\caption{(Left) Scan-averaged, Rice-debiased visibility amplitudes for all five epochs. The red dashed curves show the representative thick ring from the 2018 GMVA+ALMA observations, with a radius of $r=33\,\mu$as and a width of $w=\pm14\,\mu$as \citep{Lu2023}, overlaid for comparison. The gray shading and the vertical dashed line mark $q\geq2.3\,$G$\lambda$, beyond the null location of the 2018 GMVA+ALMA data \citep{Lu2023}. (Right) Closure phases versus the Euclidean distance $d_{\rm Euclidean}$, defined in Section~\ref{sec:visibility_properties}. The rows correspond to 2014, 2015, 2017, 2018, and 2020, from top to bottom. Error bars include the statistical $1\sigma$ uncertainty and the adopted 10\% systematic uncertainty.}
\label{fig:amp&cph}
\end{figure*}

Observationally, the 86\,GHz ring has been directly resolved only in the 2018 GMVA+ALMA observations, which benefited from the improved north--south $(u,v)$ coverage provided by phased ALMA and the GLT \citep{Lu2023}, and independent imaging of these data confirmed its diameter and the limb-brightened jet, with a less prominent central spine \citep{Kim2025}. Earlier global 86\,GHz VLBI observations spanning 2004--2017 resolved the compact core and innermost jet but lacked sufficient north--south coverage to reconstruct an underlying ring reliably by direct imaging \citep{Hada2016,Kim2018,EHTMWL2021}. 
Nevertheless, GMVA-only observations also include long east--west baselines, which sample the $(u,v)$ plane densely up to $\sim2.5\,{\rm G}\lambda$ and sparsely up to $\sim3\,{\rm G}\lambda$ (\citealt{Kim2018}; \citealt{EHTMWL2021}; see also Figure~\ref{fig:amp&cph}), allowing characteristic visibility signatures of a ring with a diameter of $\gtrsim60\,\mu$as to be investigated by methods other than image-based analyses (e.g., \citealt{miyoshi2024,Kim2025}), such as geometric modeling (e.g., \citealt{Wielgus2020}).

To this end, we reanalyze five selected 86\,GHz GMVA observations of M87 obtained in 2014, 2015, 2017, 2018 (GMVA+ALMA), and 2020, including newly reduced data sets from 2014 and 2020. The sensitive 100\,m Green Bank Telescope (GBT) participated in all selected epochs except 2020; prior to 2014, it had not participated in GMVA observations of M87 \citep{Kim2018}. By examining the visibility amplitudes and closure phases and fitting geometric models directly in the visibility domain, we test whether all five data sets suggest non-Gaussian compact substructure and, adopting the ring geometry resolved in 2018, constrain its characteristic size across these epochs.

\section{Observations}
\label{sec:obs_analysis}
\label{sec:observations}

The GMVA data sets analyzed in this work were obtained during observing campaigns in 2014, 2015, 2017, 2018, and 2020. We primarily selected observations with the GBT to ensure high sensitivity on long baselines for more reliable analysis of the fine-scale structure in M87. Although the GBT did not participate in the 2020 observations, we included this data set because the GMVA had been upgraded to a recording rate of 4\,Gbps, providing a wider bandwidth and improved sensitivity compared with previous GMVA observations. We used calibrated visibility data from the 2015, 2017, and 2018 observations \citep{Kim2018,EHTMWL2021,Lu2023}, to which we refer for full details. The newly reduced 2014 February 14 and 2020 April 27 data sets were calibrated in the Astronomical Image Processing System (AIPS; \citealt{Greisen2003}) and imaged in Difmap \citep{Shepherd1997} following standard procedures such as those described in \citet{Kim2018}. Appendix~\ref{sec:apx-observations} lists the participating stations and recording setups of all epochs and describes the observations, calibration steps, $(u,v)$ coverage, and images of the newly reduced epochs. The fully self-calibrated data were scan-averaged, with a 10\% systematic uncertainty added to account for residual calibration errors, as in previous analyses \citep{Kim2018,EHT2019d,Wielgus2020}, and visibility amplitudes were Rice-debiased. Amplitudes that became zero after debiasing were excluded from the analysis. We denote the projected baseline length by $q=\sqrt{u^2+v^2}$.

\section{Signatures of Non-Gaussian Structure}
\label{sec:results}
\label{sec:visibility_properties}

Figure~\ref{fig:amp&cph} shows, for all five observations, the scan-averaged visibility amplitudes versus $(u,v)$ distance and the closure phases versus the Euclidean distance, $d_{\rm Euclidean}=\sqrt{u^{2}_{1}+v^{2}_{1}+u^{2}_{2}+v^{2}_{2}+u^{2}_{3}+v^{2}_{3}}$, where $u_{i}$ and $v_{i}$ are the $(u,v)$ coordinates of the $i$th baseline of a triangle. The amplitudes decline toward minima at $q_{\rm min}\simeq1.8$--$2.4$\,G$\lambda$ and then recover on longer baselines, as further examined in Appendix~\ref{sec:apx-visibility}. The minimum scan-averaged and Rice-debiased amplitudes range from 3.3 to 12.0\,mJy. Near $3$\,G$\lambda$, correlated flux densities of $\gtrsim50$\,mJy are measured, reaching $\sim230$\,mJy in 2017. In the GMVA-only epochs, however, these come from only one to five detections per epoch on baselines between the Maunakea (MK) station and European stations, with a signal-to-noise ratio (S/N) below 4.

Closure phases on compact triangles cluster near $0^\circ$, whereas those on triangles containing long baselines show significant departures. To quantify these departures, we computed the reduced $\chi^2_{\rm CP}=(1/N)\sum(\psi_c/\sigma_c)^2$ for closure phases on triangles containing at least one baseline longer than $2.1$\,G$\lambda$, where $\psi_c$ and $\sigma_c$ are the $N$ closure phases and their uncertainties, including the 10\% systematic error of the visibilities. The 2014, 2015, 2017, 2018, and 2020 data yield $\chi^2_{\rm CP}$ values of 4.08, 5.24, 2.55, 59.72, and 1.88, respectively, rejecting closure phases consistent with $0^{\circ}$ at $>5\sigma$ in 2014, 2015, 2017, and 2018, and at $\sim3.9\sigma$ in 2020. The measurements, test statistic, and representative time series of closure phases are given in Appendix~\ref{sec:apx-visibility}. A single Gaussian cannot produce either the amplitude recovery or these closure-phase departures, because its amplitude decreases monotonically and its closure phases are $0^{\circ}$ on all triangles (Appendix~\ref{sec:apx-geometric}). A centrally symmetric structure, such as a thin ring or a uniform disk, produces closure phases of exactly $0^{\circ}$ or $\pm180^{\circ}$, whereas intermediate values can arise from an asymmetric structure. Together, the amplitude recovery and the closure-phase departures from $0^{\circ}$ suggest non-Gaussian compact structure of comparable characteristic size across the observations, and the absence of clustering at $\pm180^{\circ}$ may indicate an asymmetric structure (see Appendix~\ref{sec:apx-visibility}), such as a localized bright region whose position changes between epochs \citep{Saiz2026}. The statistical significance of this behavior, however, differs among the epochs.

\section{Geometric Modeling and Results}
\label{sec:modeling}

\subsection{Modeling Approach}
\label{sec:modeling_approach}

The non-Gaussian and possibly asymmetric compact structure inferred in Section~\ref{sec:visibility_properties} cannot be modeled uniquely with the GMVA-only data, whose long baselines are oriented predominantly east--west. On these baselines, a symmetric ring and asymmetric models such as a double Gaussian or a crescent can produce similar visibilities. We note that a single circular Gaussian also yields reduced $\chi^2$ values comparable to those of the symmetric ring models in the GMVA-only epochs (Section~\ref{sec:geometric_modeling_results}). We nevertheless assumed a symmetric thin ring as the simplest physically motivated model, guided by the ring resolved in the 2018 GMVA+ALMA image \citep{Lu2023} and by GRMHD predictions of ring-like 86\,GHz emission \citep{palumbo24,Saiz2026}, and used its diameter only as a measure of the characteristic size.

We performed geometric modeling of the data with the thin ring, together with a uniform disk as its filled limiting case and, for comparison, a circular Gaussian. Because a thin ring and a uniform disk with the same first null differ in diameter by a factor of approximately 1.59 (Appendix~\ref{sec:apx-geometric}), we report their diameters separately and do not interpret the range between them as a confidence interval. To test whether the thin ring and uniform disk describe the data better than a single circular Gaussian, we compared the reduced $\chi^2$ values of the three models. We computed model visibility amplitudes and closure phases with eht-imaging \citep{Chael2018}, varying the diameter (the FWHM for the Gaussian) over $1$--$200\,\mu$as with the compact flux density fixed at the values in Table~\ref{tab:model_stats_real}. These values were adopted from the previous analyses for 2015, 2017, and 2018 \citep{Kim2018,EHTMWL2021,Lu2023} and were measured from our CLEAN images for 2014 and 2020. The agreement between each model and the data was quantified by the total reduced chi-square,
\begin{equation}
    \chi^{2}_{\rm tot} = \chi^{2}_{\rm amp} + \chi^{2}_{\rm cph},
    \label{eq:chi2}
\end{equation}
where $\chi^{2}_{\rm amp}$ and $\chi^{2}_{\rm cph}$ are the reduced $\chi^{2}$ values for the visibility amplitudes and closure phases, respectively. For each model and epoch, we constructed the probability density function (PDF) of the diameter as
\begin{equation}
    {\rm PDF}(d) = A\,e^{-\chi^{2}_{\rm tot}(d)/2},
    \label{eq:pdf}
\end{equation}
where $A$ is the normalization factor. From these PDFs, we determined the most probable points (MPs), corresponding to the best-fit diameters at the PDF maxima, and the 68\% and 95\% confidence intervals (C.I.s) of the diameters. These intervals are conditional on the adopted model, flux, data selection, and error treatment.

To reduce bias from the extended M87 jet, we excluded visibilities at $q\leq0.5$\,G$\lambda$ from the geometric fits. This filtering does not isolate the compact ring perfectly, but synthetic tests show that it narrows the diameter PDFs and changes the recovered MPs by at most $1.4\,\mu$as (Appendix~\ref{sec:apx-synthetic_data_test}). Synthetic tests with the actual $(u,v)$ coverage (Appendix~\ref{sec:apx-synthetic_data_test}) recover diameters $1.1$--$4.4\,\mu$as larger than the ground truth, and we adopt a separate $5\,\mu$as systematic uncertainty.

\subsection{Geometric Constraints}
\label{sec:geometric_modeling_results}

\begin{figure*}[t]
\includegraphics[width=\textwidth]{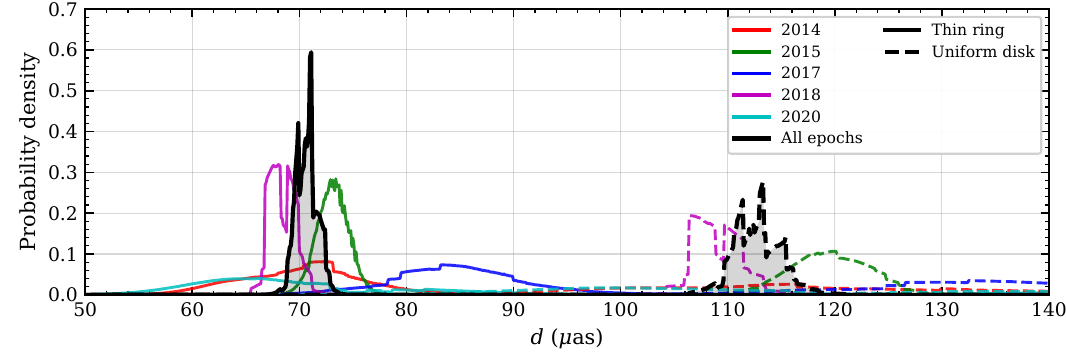}
\caption{PDFs of the diameter $d$ for the thin-ring (solid) and uniform-disk (dashed) models fitted to the GMVA observations from 2014 to 2020, colored by epoch. Black curves with gray shading show the joint PDF constructed from the individual PDFs over all five epochs.
\label{fig:ring_disk_pdf}}
\end{figure*}

\begin{table}[t]
\centering
\caption{Results of the Thin-Ring and Uniform-Disk Geometric Fitting}
\label{tab:model_stats_real}
\setlength{\tabcolsep}{3pt}
\renewcommand{\arraystretch}{1.1}
\begin{tabular*}{\linewidth}{@{\extracolsep{\fill}}ccccc@{}}
\hline\hline
Epoch & Flux & \multicolumn{3}{c}{$d$ ($\mu$as)} \\
\cline{3-5}
(yyyy) & (Jy) & MP & 68\% C.I. & 95\% C.I. \\
\hline
\multicolumn{5}{c}{Thin-ring model} \\
\hline
2014 & 0.42\tablenotemark{a} & 72.3 & $71.0^{+5.1}_{-7.3}\pm5$ & $71.0^{+80.8}_{-14.7}\pm5$ \\
2015 & 0.67\tablenotemark{b} & 73.4 & $73.1^{+1.7}_{-1.4}\pm5$ & $73.1^{+3.0}_{-3.0}\pm5$ \\
2017 & 0.73\tablenotemark{b} & 83.3 & $84.5^{+5.4}_{-6.0}\pm5$ & $84.5^{+13.5}_{-13.1}\pm5$ \\
2018 & 0.57\tablenotemark{b} & 68.0 & $68.2^{+1.4}_{-1.4}\pm5$ & $68.2^{+2.7}_{-1.7}\pm5$ \\
2020 & 0.49\tablenotemark{a} & 66.0 & $71.6^{+83.4}_{-16.1}\pm5$ & $71.6^{+111.6}_{-20.1}\pm5$ \\
\hline
Total & & 71.1 & $70.7^{+0.9}_{-1.3}\pm5$ & $70.7^{+1.9}_{-1.8}\pm5$ \\
\hline
\multicolumn{5}{c}{Uniform-disk model} \\
\hline
2014 & 0.42\tablenotemark{a} & 116.2 & $118.8^{+17.1}_{-24.8}\pm5$ & $118.8^{+53.5}_{-30.7}\pm5$ \\
2015 & 0.67\tablenotemark{b} & 119.9 & $119.5^{+4.0}_{-3.6}\pm5$ & $119.5^{+7.5}_{-7.6}\pm5$ \\
2017 & 0.73\tablenotemark{b} & 132.5 & $135.1^{+13.7}_{-12.9}\pm5$ & $135.1^{+33.8}_{-26.8}\pm5$ \\
2018 & 0.57\tablenotemark{b} & 106.6 & $108.7^{+2.4}_{-2.3}\pm5$ & $108.7^{+4.6}_{-3.9}\pm5$ \\
2020 & 0.49\tablenotemark{a} & 99.2 & $130.8^{+40.9}_{-43.8}\pm5$ & $130.8^{+65.7}_{-47.5}\pm5$ \\
\hline
Total & & 113.3 & $112.7^{+2.7}_{-2.2}\pm5$ & $112.7^{+4.6}_{-4.6}\pm5$ \\
\hline
\end{tabular*}
\tablenotetext{a}{Sum of the CLEAN components within a $0.15\times0.15$\,mas window centered on the intensity peak.}
\tablenotetext{b}{Adopted from \citet{Kim2018}, \citet{EHTMWL2021}, and \citet{Lu2023}, respectively.}
\tablecomments{MP is the most probable point and C.I. is the confidence interval (Section~\ref{sec:modeling_approach}). The C.I.s are quoted around the posterior median. For each diameter, the asymmetric uncertainty is statistical; the following $\pm5\,\mu$as term is a separate systematic uncertainty derived from the synthetic recovery tests in Appendix~\ref{sec:apx-synthetic_data_test}. It is not included in the C.I.s and, as a common modeling uncertainty, is not reduced in the joint fit.}
\end{table}

Figure~\ref{fig:ring_disk_pdf} shows the PDFs of the fitted diameters for the thin-ring and uniform-disk models, and Table~\ref{tab:model_stats_real} lists their MPs and C.I.s. Combining all epochs, the thin-ring and uniform-disk models yield diameters of $70.7^{+1.9}_{-1.8}\,({\rm statistical})\pm5\,({\rm systematic})\,\mu$as and $112.7^{+4.6}_{-4.6}\,({\rm statistical})\pm5\,({\rm systematic})\,\mu$as, respectively, at 95\% confidence. The 2015 and 2018 epochs give the tightest constraints. The 2014, 2017, and 2020 posteriors are broader, likely reflecting the more limited sensitivity and array coverage \citep[e.g.,][]{EHTMWL2021} and, in 2014 and 2020, the scarcity of robust detections near $3$\,G$\lambda$, which produces long tails toward large diameters. These epochs remain consistent with the other observations but provide only weak individual constraints.

The symmetric models reproduce the location of the amplitude minimum, which constrains the diameter, although the fit quality varies among epochs. This variation may reflect differences in sensitivity and $(u,v)$ coverage, as well as limitations of the one-component models.
To reduce the impact of these systematic uncertainties and of the unknown true source structure, we base the multi-epoch inference on the recurrence of comparable minimum locations and fitted diameters, and on the ensemble of PDFs. This inference also takes into account the different precision of the individual epochs. The narrow joint statistical interval is driven mainly by the better-constrained epochs and does not supersede the individual intervals or the common systematic uncertainty. For the 2018 GMVA+ALMA data, the thin-ring and uniform-disk diameters agree within the uncertainties with those reported by \citet{Lu2023}. A thin ring, however, has its first null at a larger $q$ than a finite-width ring of the same mean diameter. For a uniform annulus with the width of the 2018 ring ($w=\pm14\,\mu$as; \citealt{Lu2023}), the thin-ring diameter exceeds the mean diameter by a factor of 1.033, as also found from the thin- and thick-ring fits to the 2018 data \citep[68.2 and 66.0\,$\mu$as;][]{Lu2023}. This factor explains most of the $2.8\,\mu$as offset of the joint thin-ring diameter in our synthetic tests, which is included in the $5\,\mu$as systematic uncertainty (see Section~\ref{sec:modeling_approach} and Appendix~\ref{sec:apx-synthetic_data_test}).

\begin{figure}[t]
\centering
\includegraphics[width=\columnwidth]{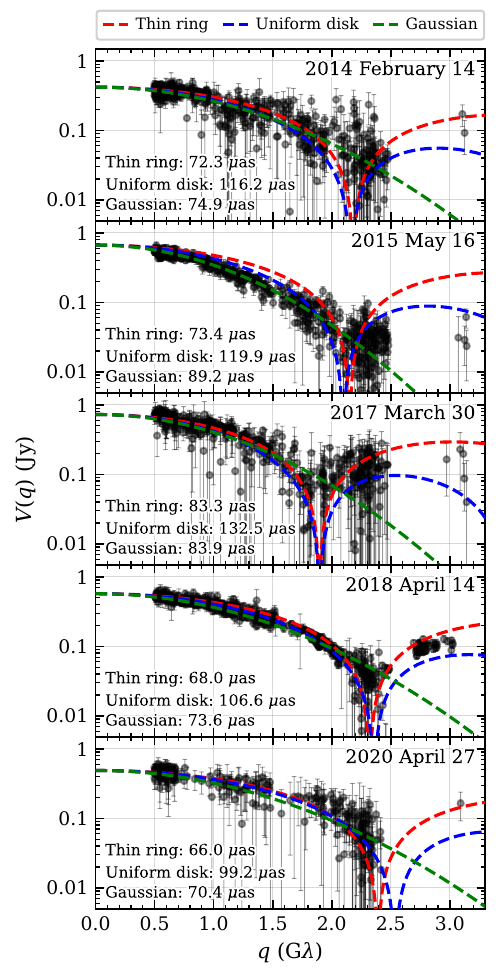}
\caption{Visibility amplitudes ($V(q)$) of the scan-averaged and debiased data as a function of $(u,v)$ distance ($q$), together with the model predictions at the fitted MPs of the thin ring (red), uniform disk (blue), and circular Gaussian (green), for the GMVA observations from 2014 to 2020. The MP diameters (FWHM for the circular Gaussian) are given in the lower left of each panel. The rows correspond to 2014, 2015, 2017, 2018, and 2020, from top to bottom. Error bars represent 1$\sigma$ uncertainties, including the adopted 10\% systematic uncertainty.
\label{fig:MP_and_amp}}
\end{figure}

\begin{figure*}[t]
\centering
\includegraphics[width=\textwidth]{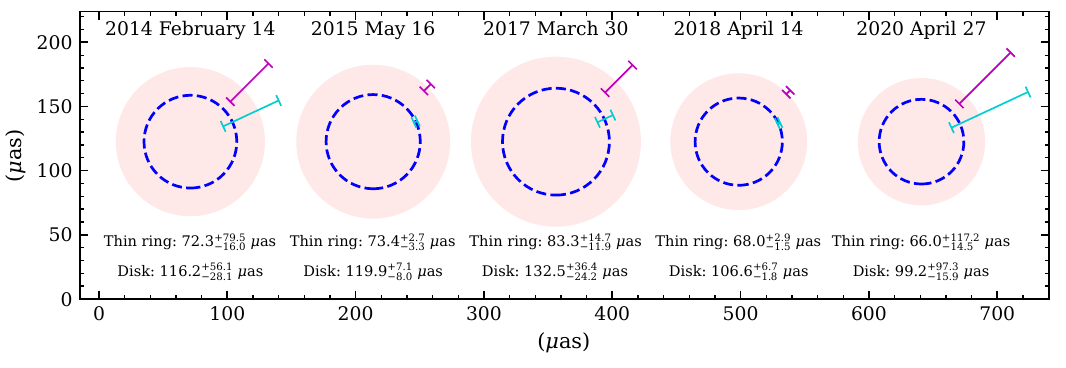}
\caption{Schematic illustration of the fitted MP of the thin ring (dashed blue circles) and the disk (shaded pink circles) for the GMVA observations from 2014 to 2020. The error bars represent the 95\% statistical C.I.s.
}
\label{fig:ring_and_disk}
\end{figure*}

Figure~\ref{fig:MP_and_amp} compares the observed amplitudes with those predicted at the MPs. The model curves recover the observed location of the minimum and recovery, and the inferred minimum locations (Table~\ref{tab:summary_of_criteria} in Appendix~\ref{sec:apx-visibility}) agree with the observational estimates within about $0.1$\,G$\lambda$ in each epoch. In most epochs, the three models give broadly similar amplitudes up to about $0.3\,$G$\lambda$ inside the minimum and differ mainly beyond it. There, the observed amplitudes generally fall between the thin-ring and uniform-disk predictions, suggesting a compact structure with finite radial width. Table~\ref{tab:model_comparison} in Appendix~\ref{sec:apx-visibility} lists the reduced $\chi^2$ values of the three models at their MPs. For the amplitudes, the Gaussian gives lower $\chi^2$ values in 2014 and 2015, whereas the thin ring and uniform disk give lower values in 2017 and 2018. In 2020, all three models fit the data. For the closure phases, the thin ring and uniform disk give lower $\chi^2$ values than the Gaussian in all epochs. The 2018 GMVA+ALMA data exclude a single Gaussian decisively because the ALMA baselines provide many high-S/N amplitudes beyond the minimum \citep{Lu2023}. Unlike the 230\,GHz EHT data, which have few baselines inside the first null and many beyond it \citep{EHT2019f}, most GMVA-only amplitudes lie inside the minimum and carry little information on the ring geometry. The $\chi^2$ comparison therefore does not clearly distinguish the three models in these epochs. We nevertheless assume the thin-ring geometry because of the non-Gaussian signatures (Section~\ref{sec:visibility_properties}) and the ring-like structure resolved in the 2018 GMVA+ALMA image \citep{Lu2023}. Figure~\ref{fig:ring_and_disk} compares the fitted thin rings and uniform disks across the five epochs. Under the ring assumption, the comparable diameters recovered by both models across the epochs indicate a ring of similar size.

\section{Discussion} \label{sec:discussion}

Under the assumption that the compact structure in the previous GMVA-only data sets of M87 is a ring, similar to the one resolved in 2018, we provide below a physical interpretation of its characteristic size. The five selected GMVA 86\,GHz observations of M87 during 2014--2020 yield thin-ring diameters that are broadly consistent with a characteristic diameter of $\sim71\,\mu$as, as obtained from the joint fit to all epochs ($70.7^{+1.9}_{-1.8}\,\mu$as at 95\% statistical confidence, with a separate $\pm5\,\mu$as systematic uncertainty), in agreement within the uncertainties with the $64^{+4}_{-8}\,\mu$as measured by \citet{Lu2023}. This characteristic size, repeatedly recovered over multiple years, remains substantially larger than the stable $\sim42\,\mu$as ring diameter measured at 230\,GHz over multiple epochs \citep{Doeleman2012,Akiyama2015,EHT2019d,EHT2024,EHT2025,Wielgus2020}. Their characteristic sizes can therefore be meaningfully compared in a time-averaged sense, with the 86\,GHz emission remaining systematically larger than the 230\,GHz ring. This frequency dependence strengthens the previous interpretation that the 86\,GHz morphology is determined not only by gravitational lensing, but also by the surrounding emitting and absorbing plasma \citep{Lu2023}. Because M87 remains substantially self-absorbed at 86\,GHz \citep{Prieto2016}, the effective synchrotron photosphere can extend beyond the photon-ring scale. Our multi-epoch measurements therefore add a temporal constraint to this picture, complementing the single-epoch imaging of the 2018 data \citep{Lu2023,Kim2025}. The plasma conditions responsible for the characteristic 86\,GHz ring-like photosphere must persist for extended periods or recur often enough to reproduce a comparable diameter over several years.

This multi-year consistency can also be considered alongside the long-term behavior of the surrounding jet. Multi-epoch GMVA images obtained between 2004 and 2015 showed a broadly consistent 86\,GHz core--jet morphology, including the limb-brightened approaching jet and a weak counterjet \citep{Kim2018}. Our visibility-domain analysis similarly recovers a comparably large fitted ring diameter across observations spanning 2014--2020. These observations also sample substantially different states of M87. The 2017 GMVA epoch immediately preceded the historically low 2017 EHT campaign \citep{EHTMWL2021}, whereas the 2018 GMVA+ALMA epoch was obtained during the campaign that subsequently detected very-high-energy $\gamma$-ray activity and enhanced X-ray emission \citep{Algaba2024}. Nevertheless, the larger 86\,GHz diameter is recovered in both epochs, and the 2018 ring did not require an exceptionally bright radio or millimeter core. Together with the long-lived high-turnover nuclear spectrum measured by the Korean VLBI Network (KVN) \citep{Kim2018KVN}, these results are consistent with the characteristic ring--jet geometry surviving over many years and through changes in nuclear activity, even though its detailed brightness distribution and fitted diameter may vary. We note that this interpretation relies on the assumption that the compact emission in the GMVA-only epochs shares the ring-like geometry resolved in 2018.

This long-term structural continuity provides an important constraint on the physical origin of the 86\,GHz ring. Recent GRMHD calculations illustrate several, not necessarily exclusive, ways of producing such an enlarged structure. \citet{Saiz2026} find that the 86\,GHz ring is considerably more time-variable than its 230\,GHz counterpart, with typical diameters of $\sim50$--$60\,\mu$as and larger $\sim60$--$70\,\mu$as structures appearing preferentially during strongly magnetically arrested states and magnetic-flux eruptions into the jet. On the other hand, the morphology also depends sensitively on the radiative microphysics. Models with predominantly thermal electron prescriptions can produce 86\,GHz emission regions smaller than observed, even for MAD configurations, while changes in the electron energy distribution and the inclusion of accelerated or nonthermal particles can substantially alter the spatial extent of the jet (e.g., \citealt{Fromm2026}) and its low-frequency synchrotron emission \citep{Davelaar2019,palumbo24}. Thus, the observed large 86\,GHz ring does not by itself require M87 to have been undergoing a MAD eruption at every epoch. More realistically, its size may reflect a combination of magnetic flux, electron heating and acceleration, and synchrotron opacity in the accretion flow, jet sheath, and surrounding wind. Magnetic-flux eruptions may modulate the size and brightness of the ring without being the sole origin of the long-lived structure.

\section{Conclusions} \label{sec:conclusion}

The five selected 86\,GHz observations spanning 2014--2020 consistently reveal non-Gaussian fine-scale structure on long east--west baselines extending to $\sim3\,{\rm G}\lambda$. A ring-like geometry provides a natural interpretation of these signatures, although other non-Gaussian structures cannot be excluded with the present $(u,v)$ coverage. Assuming that the compact structure is indeed ring-like, the joint thin-ring fit gives a characteristic diameter of $70.7^{+1.9}_{-1.8}\,({\rm stat.})\pm5\,({\rm sys.})\,\mu$as, indicating a comparably large structure across multiple years. Its larger size than the $\sim42\,\mu$as ring at 230\,GHz supports a persistent contribution from the surrounding plasma, whose morphology may be governed by magnetic-flux activity, synchrotron opacity, and electron heating and acceleration.

\begin{acknowledgments}
Deokhyeong Lee and Jae-Young Kim are supported for this research by the National Research Foundation of Korea (NRF) grant funded by the Korean government (Ministry of Science and ICT; grant no. 2022R1C1C1005255, RS-2022-NR071771). This research was supported by the Korea Astronomy and Space Science Institute under the R\&D program (Project No. 2026-2-844-01/RS-2026-25587698) supervised by the Korea AeroSpace Administration. This work was supported by the InnoCORE program of the Ministry of Science and ICT (UNIST 1.260036.01).
This work was supported by National Research Foundation of Korea (NRF) grants funded by the Korea government (MSIT; RS-2024-00449206 and RS-2025-02214038). This research has been supported by the POSCO Science Fellowship of POSCO TJ Park Foundation. This research was supported by the Global-Learning \& Academic research institution for Master’s, PhD students, and Postdocs (G-LAMP) Program of the National Research Foundation of Korea (NRF) grant funded by the Ministry of Education (RS-2025-25442355). This work was supported by the BK21 FOUR program through the National Research Foundation of Korea (NRF) under the Ministry of Education (Kyung Hee University, Human Education Team for the Next Generation of Space Exploration).
This research has made use of data obtained with the Global Millimeter VLBI Array (GMVA), which consists of telescopes operated by the MPIfR, IRAM, Onsala, Mets\"ahovi, Yebes, the Korean VLBI Network, the Greenland Telescope, the Green Bank Observatory and the Very Long Baseline Array (VLBA). The VLBA and the GBT are facilities of the National Science Foundation operated under cooperative agreement by Associated Universities, Inc. The data were correlated at the correlator of the MPIfR in Bonn, Germany.
\end{acknowledgments}

\vspace{5mm}
\facilities{GMVA}

\software{AIPS \citep{Greisen2003},
          Astropy \citep{astropy2022},
          Difmap \citep{Shepherd1997}, 
          eht-imaging \citep{Chael2018}
          }

\appendix

\section{Observations, Calibration, and Images}
\label{sec:apx-observations}

The five GMVA observations analyzed in this work used various combinations of millimeter-VLBI stations, typically including Effelsberg (EF), Mets\"ahovi (MH), Yebes (YS), Onsala (ON), Pico Veleta (PV), the phased Plateau de Bure Interferometer (PdBI), the GBT, and eight stations of the Very Long Baseline Array (VLBA), excluding Hancock (HN) and Saint Croix (SC). The 2015, 2017, and 2018 observations were recorded at 2\,Gbps with a total bandwidth of 512\,MHz, and their longest baselines extended to $\sim3\,{\rm G}\lambda$ in the east--west direction, primarily connecting PV and PdBI to the Maunakea (MK) station of the VLBA \citep{Kim2018,EHTMWL2021,Lu2023}. The two newly reduced data sets of M87 were obtained on 2014 February 14 and 2020 April 27 under the National Radio Astronomy Observatory (NRAO) project codes GA029 and C201E, respectively. The 2014 observations included EF, PV, GBT, and eight VLBA stations, while the 2020 observations included EF, MH, ON, YS, and eight VLBA stations. Both were full-track observations designed for deep imaging of M87, recorded at 2 and 4\,Gbps with bandwidths of 256 and 512\,MHz per polarization, respectively.
The GMVA 2014 and 2020 data sets were calibrated using AIPS \citep{Greisen2003}, developed by NRAO, following standard procedures such as those described in \citet{Kim2018}. Because the calibration and sensitivity of these data sets have not been described elsewhere, we provide additional details here. Their phases were calibrated primarily using the FRING task in AIPS in two stages: manual instrumental phase calibration to correct for large time-constant, intermediate-frequency (IF)-dependent delays and phases, followed by global fringe fitting to determine time-variable delays, rates, and phases. The global fringe fitting itself was performed in two rounds. The first used a relatively long solution interval of 4\,min and an S/N threshold of 4.1 to determine and correct slowly varying instrumental errors, including delays and rates. The second used a shorter solution interval of 1\,min with the same S/N threshold to remove more rapidly varying atmospheric phase errors. The GBT was used as the reference antenna throughout the phase calibration of the GMVA 2014 data set, while Los Alamos (LA) served as the reference antenna for the GMVA 2020 observations. Final bandpass corrections were derived from the globally fringe-fitted observations of 3C~273 and 3C~279 in both epochs. After the remaining a priori amplitude calibrations were applied, the data were exported to Difmap \citep{Shepherd1997} for imaging through iterative CLEAN and phase and amplitude self-calibration, until the rms noise in the residual map no longer decreased substantially (see also \citealt{Kim2018}).

\begin{figure}[!htbp]
    \centerline{\includegraphics[width=0.72\textwidth]{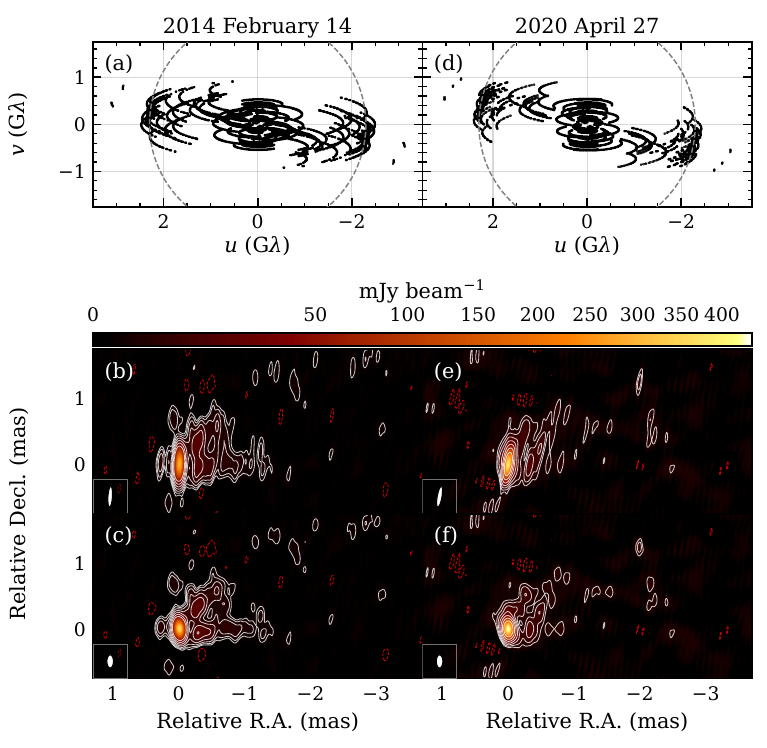}}
    \caption{
    $(u,v)$ coverages and images of M87 observed by the GMVA in 2014 (left; panels a--c) and 2020 (right; panels d--f).
    (a), (d) Fringe-detected $(u,v)$ coverage. The dashed circle represents a baseline length of 2.3\,G$\lambda$.
    (b), (e) Fully self-calibrated and cleaned images. The color bar indicates Stokes $I$ intensity and is common to all four images. Contours are drawn at $3\sigma\times[-1,1,2,4,8,16,32,64]$ intensity levels, where $\sigma = 0.25$ and 0.9\,mJy\,beam$^{-1}$ for 2014 and 2020, respectively. The beam size, indicated by the white ellipse in the bottom left corner, is 0.32$\times$0.07\,mas with a beam position angle of $-3.6^{\circ}$ (2014) and $-10.0^{\circ}$ (2020).
    (c), (f) The same as (b) and (e) but restored by a beam with 0.2$\times$0.1\,mas size.
    \label{fig:GMVA2014_2020}}
\end{figure}

Figure~\ref{fig:GMVA2014_2020} presents $(u,v)$ coverage and images of M87 obtained from the GMVA observations in 2014 and 2020. The 2014 image is broadly similar to the image from the 2014 February High Sensitivity Array (HSA) 86\,GHz observations presented by \citet{Hada2016} and \citet{Kim2018}. We therefore omit a separate detailed description of 2014 HSA observations. Despite the relatively limited array sensitivity due to the absence of sensitive stations such as the GBT and the Northern Extended Millimeter Array, the 2020 images reveal features commonly observed in the inner jet of M87, including the compact core and the limb-brightened, northwest-directed approaching jet \citep{Hada2016,Walker2018,Kim2018,EHTMWL2021,Lu2023}. The counterjet, however, is not clearly detected above the image noise level of $\sigma=0.9$\,mJy\,beam$^{-1}$. The jet position angle, estimated from the midpoint between the two bright jet edges, is $-(57\pm12)^{\circ}$, consistent with previous measurements of $\sim-(60^{\circ}$--$80^{\circ})$ within the uncertainties \citep{Walker2018,Cui2023}.

\section{Additional Visibility Diagnostics}
\label{sec:apx-visibility}

\begin{figure*}[t]
\centering
\includegraphics[width=0.9\textwidth]{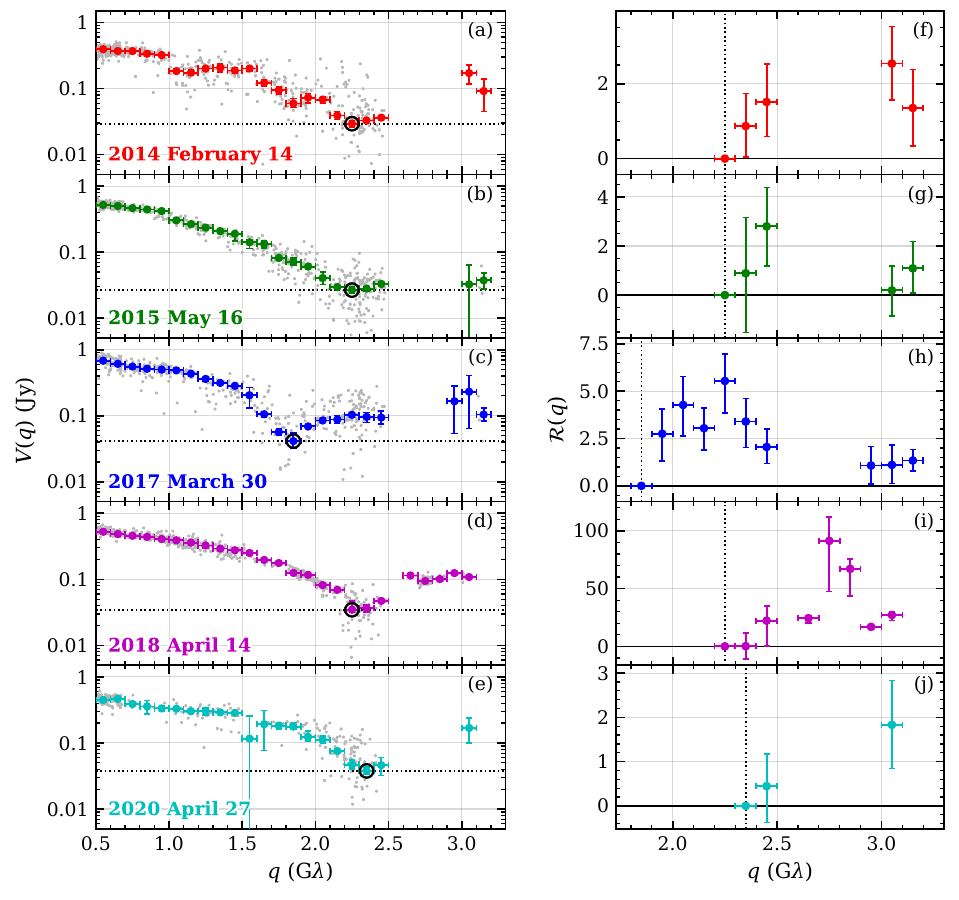}
\caption{(a)--(e) Rice-debiased visibility amplitudes (gray) and their inverse-variance weighted means in $0.1\,$G$\lambda$ bins (colored). The minimum bin is circled in black, and its level is marked by the dotted line. (f)--(j) $\mathcal{R}(q)$ of the bins beyond the minimum; the vertical dotted lines mark $q_{\rm min}$. Error bars show the 68\% intervals from bootstrap resampling, and horizontal bars show the bin width.}
\label{fig:trec}
\end{figure*}

To examine the amplitudes beyond the minimum, we binned the Rice-debiased amplitudes in $0.1\,$G$\lambda$ intervals of $q$ for this diagnostic only (Figure~\ref{fig:trec}). In each bin, we computed the inverse-variance weighted mean amplitude $V(q)$ using the thermal uncertainties, where $q$ denotes the bin center. The minimum bin, centered at $q_{\rm min}$, was defined as the bin with the lowest $V(q)$ among bins centered at $1.5$--$2.8\,$G$\lambda$. For each bin beyond it, we computed the significance of the amplitude rise as
\begin{equation}
\mathcal{R}(q)=\frac{V(q)-V(q_{\rm min})}{\sqrt{\sigma_{V(q)}^{2}+\sigma_{V(q_{\rm min})}^{2}}},
\end{equation}
where $\sigma_{V(q)}$ and $\sigma_{V(q_{\rm min})}$ are the uncertainties of the weighted means. The uncertainties of $\mathcal{R}(q)$ were estimated by bootstrap resampling, in which the measurements within each bin were resampled with replacement before computing $V(q)$ and $\mathcal{R}(q)$. For bins with fewer than three measurements, $V(q)$ was instead drawn from a normal distribution with a standard deviation of $\sigma_{V(q)}$.
In all five epochs, $\mathcal{R}(q)$ remains positive in every bin beyond the minimum, including the longest baselines at $q>2.6\,$G$\lambda$. Together with the closure phases departing from $0^{\circ}$ on long-baseline triangles (Section~\ref{sec:visibility_properties}), this behavior indicates that the compact emission is not a simple single Gaussian component.

\begin{figure*}[t]
\centering
\includegraphics[width=0.9\textwidth]{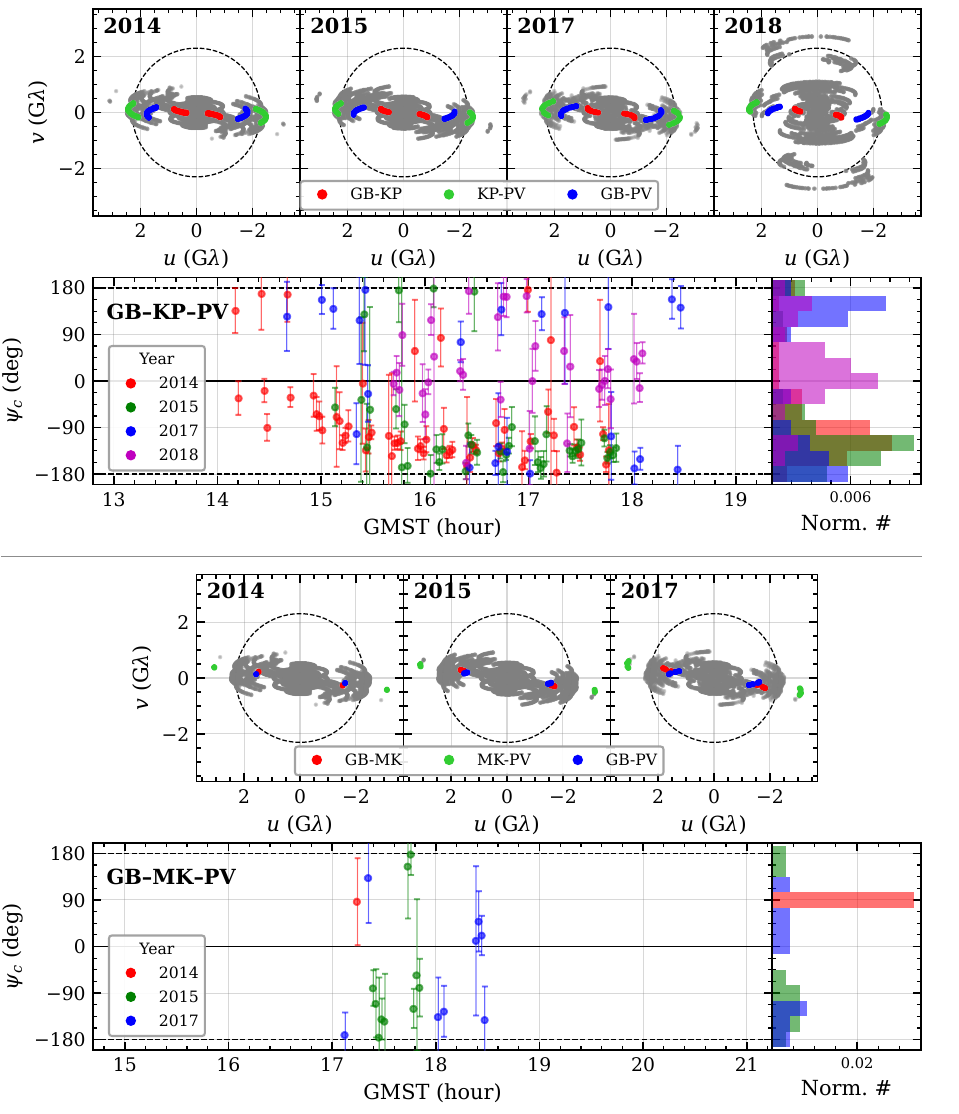}
\caption{Closure phases of the (top) GB--KP--PV and (bottom) GB--MK--PV triangles, computed from 100\,s time-averaged data sets for clarity. For each triangle, the top row shows the $(u,v)$ coverage of each observation, with the involved baselines colored red, green, and blue. The dashed circle marks a baseline length of $q=2.3$\,G$\lambda$. The bottom row shows the closure phase ($\psi_c$) versus Greenwich mean sidereal time (GMST) and the histograms.
}
\label{fig:cphase_epoch}
\end{figure*}

For the $\chi^2_{\rm CP}$ test in Section~\ref{sec:visibility_properties}, we selected closure phases on triangles with at least one baseline longer than $2.1\,$G$\lambda$, the lower end of the $q_{\rm null}=2.1$--$2.6\,$G$\lambda$ range reported by \citet{Lu2023}, and expressed the deviation from closure phases consistent with $0^{\circ}$ in units of Gaussian $\sigma$, with the 10\% systematic error added to the visibility uncertainties as in the geometric modeling. Table~\ref{tab:summary_of_criteria} lists the resulting values together with the minimum amplitudes and null locations of each epoch.
Figure~\ref{fig:cphase_epoch} illustrates the behavior with closure phases as a function of observing time for the GB--KP--PV and GB--MK--PV triangles in the epochs for which those triangles are available, where GB and KP denote the GBT and the VLBA station at Kitt Peak, respectively. These triangles include GB and PV, the most sensitive stations in North America and Europe, and contain the long KP--PV or MK--PV baseline ($q\gtrsim2.3\,$G$\lambda$). The plotted measurements show persistent nonzero closure phases, but they should be regarded as representative examples rather than complete or uniform coverage of all five epochs. The 2018 GB--KP--PV closure phases show a different trend from those in the earlier epochs. Such differences can arise from changes in the compact structure, such as brightness asymmetry along the ring (e.g., hot spots; \citealt{Saiz2026}). 

Table~\ref{tab:model_comparison} lists the reduced $\chi^2$ values of the circular Gaussian, thin-ring, and uniform-disk fits discussed in Section~\ref{sec:geometric_modeling_results}. The Gaussian gives the lowest $\chi^2_{\rm tot}$ only in 2015, whereas the thin ring or the uniform disk gives a lower value in the other epochs. In the GMVA-only epochs, these differences depend on a small number of long-baseline amplitudes beyond the minimum, most of them measured at low S/N. All three models fit the 2020 amplitudes within the uncertainties. In 2018, the Gaussian is excluded mainly by the closure phases near $\pm180^{\circ}$ and by the recovered amplitudes on the ALMA baselines.

\begin{table}[t]
\centering
\caption{Summary of Several Characteristics of the Visibilities for Each GMVA Epoch}
\label{tab:summary_of_criteria}
\setlength{\tabcolsep}{3pt}
\renewcommand{\arraystretch}{1.1}
\begin{tabular*}{\columnwidth}{@{\extracolsep{\fill}}ccccc@{}}
\toprule \toprule
Year & $V(q)_{\rm min}$ & $q_{\rm null}$\tablenotemark{a} & $\chi^2_{\rm CP}$\tablenotemark{b} & $\sigma_{\rm CP}$\tablenotemark{c} \\
(yyyy) & (mJy) & (G$\lambda$) & & \\
\midrule
2014 & 7.4 & $\sim$2.2 & 4.08 & 6.80 \\
2015 & 4.6 & $\sim$2.2 & 5.24 & 15.46 \\
2017 & 11.3 & $\sim$1.9 & 2.55 & 6.22 \\
2018 & 3.3 & $\sim$2.3 & 59.72 & $\sim$57 \\
2020 & 12.0 & $\sim$2.4 & 1.88 & 3.93 \\
\bottomrule
\end{tabular*}
\tablenotetext{a}{Derived from the MP of the geometric modeling.}
\tablenotetext{b}{Reduced $\chi^2$ of the $N$ closure phases on triangles with at least one baseline longer than $2.1\,$G$\lambda$ (Section~\ref{sec:visibility_properties}).}
\tablenotetext{c}{Significance of the departure of these closure phases from $0^{\circ}$, in units of the Gaussian standard deviation.}
\end{table}

\begin{table}[t]
\centering
\caption{Comparison of the Circular Gaussian, Thin-Ring, and Uniform-Disk Fits}
\label{tab:model_comparison}
\setlength{\tabcolsep}{3pt}
\renewcommand{\arraystretch}{1.1}
\begin{tabular*}{\linewidth}{@{\extracolsep{\fill}}cccccc@{}}
\hline\hline
Epoch & Model & $d$\tablenotemark{a} & $\chi^2_{\rm amp}$ & $\chi^2_{\rm cph}$ & $\chi^2_{\rm tot}$ \\
(yyyy) & & ($\mu$as) & & & \\
\hline
2014 & Gaussian & 74.9 & 1.18 & 1.13 & 2.31 \\
     & Thin ring & 72.3 & 1.35 & 0.80 & 2.14 \\
     & Disk & 116.2 & 1.26 & 0.80 & 2.05 \\
\hline
2015 & Gaussian & 89.2 & 1.81 & 2.36 & 4.18 \\
     & Thin ring & 73.4 & 17.16 & 1.95 & 19.11 \\
     & Disk & 119.9 & 5.66 & 2.14 & 7.79 \\
\hline
2017 & Gaussian & 83.9 & 1.67 & 3.76 & 5.43 \\
     & Thin ring & 83.3 & 1.13 & 1.34 & 2.47 \\
     & Disk & 132.5 & 1.34 & 1.34 & 2.68 \\
\hline
2018 & Gaussian & 73.6 & 6.45 & 33.94 & 40.39 \\
     & Thin ring & 68.0 & 3.82 & 3.42 & 7.24 \\
     & Disk & 106.6 & 3.83 & 3.41 & 7.24 \\
\hline
2020 & Gaussian & 70.4 & 0.73 & 1.81 & 2.54 \\
     & Thin ring & 66.0 & 0.66 & 1.18 & 1.84 \\
     & Disk & 99.2 & 0.59 & 1.29 & 1.87 \\
\hline
\end{tabular*}
\tablenotetext{a}{MP diameter; FWHM for the Gaussian.}
\end{table}

\begin{figure*}[t!]
\includegraphics[width=\textwidth]{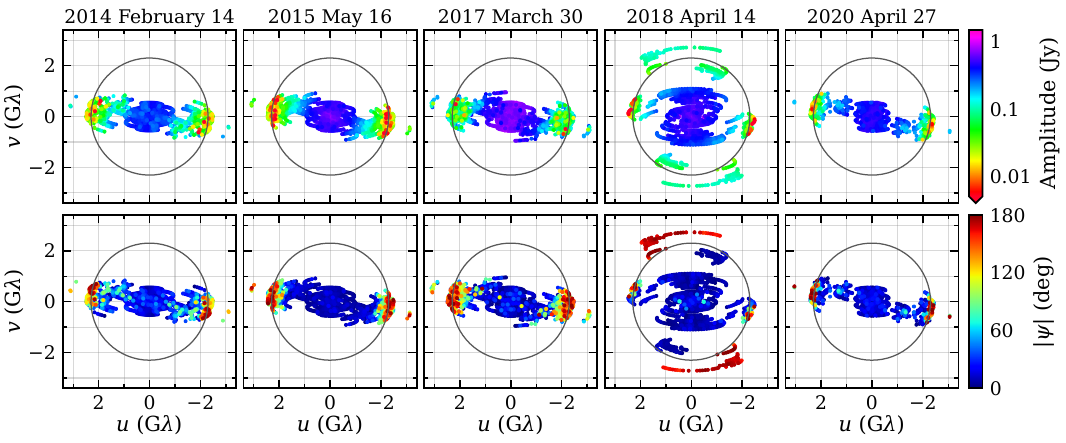}
\caption{$(u,v)$-coverage of the five GMVA observations, with each scan-averaged visibility color-coded by its amplitude on a logarithmic scale (top row) and by the absolute value of its phase, $|\psi|$ (bottom row). The gray circle marks a baseline length of $2.3\,$G$\lambda$. For 2018, the phases are measured with respect to the center of the ring. The columns correspond to 2014, 2015, 2017, 2018, and 2020, from left to right.
}
\label{fig:uv_phase}
\end{figure*}

Figure~\ref{fig:uv_phase} shows the same data in the $(u,v)$ plane, with each visibility color-coded by its amplitude and by the absolute value of its phase, $|\psi|$. In all epochs, the faintest amplitudes lie near $q\simeq2.3\,$G$\lambda$. The median $|\psi|$ is $3$--$9^{\circ}$ at $q<1\,$G$\lambda$ and rises to $81$--$164^{\circ}$ at $q>2.3\,$G$\lambda$. This change is consistent with the phase reversal expected across the first visibility null of a ring-like brightness distribution (Appendix~\ref{sec:apx-geometric}), although the transition on the east--west baselines is more gradual than expected for a centrally symmetric structure.

\section{Visibility Properties of the Geometric Models}
\label{sec:apx-geometric}

Our geometric modeling analysis focused on two key properties of the visibility function of a symmetric ring model, particularly in comparison with those of a circular Gaussian. First, the visibility amplitude of a ring decreases with increasing radial $(u,v)$ distance $q$, in a manner similar to that of a Gaussian until reaching the first null at $q_{\rm null}=j_{0,1}/(2\pi r)\simeq0.383/r$, where $r$ is the ring radius and $j_{0,1}\simeq2.405$ is the first zero of the Bessel function $J_0$ (see \citealt{TMS}). Beyond this null, at $q>q_{\rm null}$, the ring visibility amplitude increases again, whereas that of a Gaussian continues to decrease. A uniform disk with the same first minimum has a diameter larger by a factor of approximately 1.59, consistent with the disk-to-ring ratios of 1.50--1.63 of the MP diameters obtained in this work (Table~\ref{tab:model_stats_real}). Second, the visibility phases of the two models differ beyond $q_{\rm null}$. In particular, an infinitely thin ring exhibits a sharp $\pm180^{\circ}$ phase change across the null, while the phase of a circular Gaussian remains at $0^{\circ}$ regardless of $q$, as is often approximately the case for a core-dominated AGN jet with weak extended emission (see, e.g., \citealt{Kovalev2005}). The phase jump of a ring is also expected to produce characteristic closure phase values of $\pm180^{\circ}$, which are robust against station-based phase errors (see also \citealt{Doeleman2012,Issaoun2019,Issaoun2021}). We can therefore regard statistically significant deviations from $0^{\circ}$ as evidence for non-Gaussian substructure within the GMVA beam scale.

\section{Synthetic Data Test Results} \label{sec:apx-synthetic_data_test}

\begin{figure*}[t]
\centering
\includegraphics[width=\textwidth]{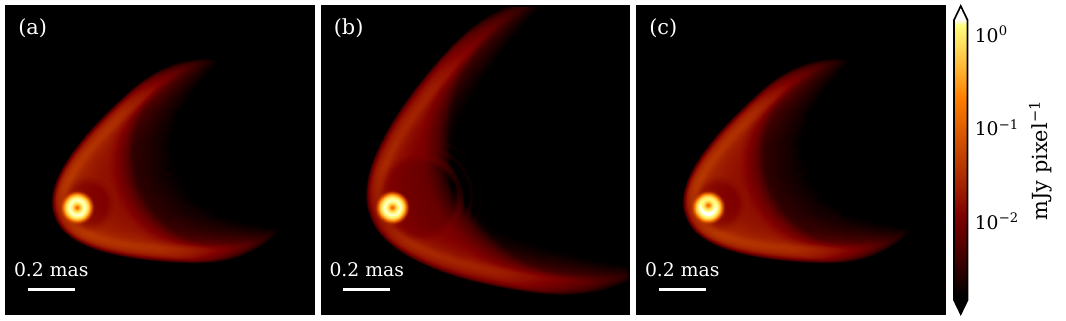}
\caption{Ground-truth images used for the synthetic data tests, blurred with a circular Gaussian of $20\,\mu$as FWHM and shown on a common logarithmic color scale. (a) Fiducial model: a thick ring with a radius of $r=33\,\mu$as, a width of $w=\pm14\,\mu$as, and flux $0.57\,$Jy, embedded in a jet of flux $0.3\,$Jy. (b) Same as (a), with the radii of the jet components increased by a factor of 1.5. (c) Same as (a), with the thick ring replaced by a uniform crescent with the same radii and flux density, whose inner disk is displaced by $10\,\mu$as to the north.}
\label{fig:synthetic_data}
\end{figure*}

We generated synthetic data sets for each individual GMVA observation using the eht-imaging package and the ground-truth model shown in Figure~\ref{fig:synthetic_data}(a). In this model, a thick ring is embedded in an extended, limb-brightened jet. The thick ring follows the result of \citet{Lu2023}, with a radius of $r = 33\,\mu$as, a width of $w = \pm14\,\mu$as, and a flux density of 0.57\,Jy. The jet was constructed by superposing 40 ring components along the jet axis. Their centers lie between 40 and 600\,$\mu$as from the core, and their radii increase as $z^{1/2}$ where $z$ is the distance along the jet axis.
Each ring component responsible for the jet emission has a fixed width of 40\,$\mu$as. The total flux density of the jet is 0.3\,Jy. The ground-truth models were Fourier-transformed, and the resulting visibilities were sampled at exactly the same $(u,v)$ coverage as the corresponding real data sets. Thermal noise was then added to the synthetic visibilities based on the uncertainties of the real observations, such that the S/N of individual data points matched those of the corresponding data sets. 

\begin{table*}[t]
\centering
\caption{Geometric Modeling Results for the Ring and Disk Models Applied to Synthetic Data, Comparing the Cases without and with Short-Baseline Flagging}
\label{tab:synthetic_data_results}
\begin{tabular}{cccccccc}
\hline\hline
Epoch & Flux & \multicolumn{3}{c}{Without short-baseline flagging} & \multicolumn{3}{c}{With short-baseline flagging} \\
\cline{3-5}\cline{6-8}
& & \multicolumn{3}{c}{$d$ ($\mu$as)} & \multicolumn{3}{c}{$d$ ($\mu$as)} \\
(yyyy) & (Jy) & MP & 68\% C.I. & 95\% C.I. & MP & 68\% C.I. & 95\% C.I. \\
\hline
\multicolumn{8}{c}{Thin-ring model} \\
\hline
2014 & 0.57 & 68.9 & $69.4^{+5.6}_{-7.5}$ & $69.4^{+90.5}_{-14.4}$ & 68.9 & $68.8^{+3.5}_{-3.5}$ & $68.8^{+7.4}_{-8.3}$ \\
2015 & 0.57 & 69.5 & $69.0^{+1.9}_{-2.2}$ & $69.0^{+4.9}_{-4.7}$ & 69.5 & $69.0^{+1.6}_{-1.1}$ & $69.0^{+2.8}_{-3.0}$ \\
2017 & 0.57 & 72.9 & $73.1^{+11.1}_{-16.9}$ & $73.1^{+82.7}_{-27.6}$ & 72.9 & $70.6^{+7.6}_{-6.8}$ & $70.6^{+19.3}_{-19.1}$ \\
2018 & 0.57 & 68.8 & $68.7^{+1.1}_{-1.2}$ & $68.7^{+2.4}_{-2.1}$ & 68.8 & $68.6^{+1.0}_{-0.8}$ & $68.6^{+1.8}_{-1.7}$ \\
2020 & 0.57 & 67.8 & $80.2^{+84.9}_{-25.2}$ & $80.2^{+108.7}_{-30.4}$ & 67.8 & $71.7^{+7.5}_{-12.2}$ & $71.7^{+101.5}_{-15.4}$ \\
\hline
Total &  & 68.8 & $68.8^{+0.9}_{-1.0}$ & $68.8^{+1.9}_{-1.9}$ & 68.8 & $68.8^{+0.8}_{-0.7}$ & $68.8^{+1.6}_{-1.4}$ \\
\hline
\multicolumn{8}{c}{Uniform-disk model} \\
\hline
2014 & 0.57 & 109.2 & $116.1^{+17.4}_{-25.9}$ & $116.1^{+67.4}_{-30.3}$ & 109.2 & $109.5^{+6.9}_{-11.4}$ & $109.5^{+28.0}_{-20.1}$ \\
2015 & 0.57 & 109.6 & $108.6^{+4.3}_{-5.3}$ & $108.6^{+11.5}_{-10.5}$ & 109.6 & $108.8^{+3.5}_{-2.8}$ & $108.8^{+5.8}_{-7.9}$ \\
2017 & 0.57 & 109.6 & $109.3^{+17.2}_{-23.4}$ & $109.3^{+62.9}_{-39.3}$ & 110.9 & $106.6^{+13.4}_{-12.5}$ & $106.6^{+25.7}_{-27.1}$ \\
2018 & 0.57 & 109.6 & $109.5^{+2.0}_{-3.0}$ & $109.5^{+5.5}_{-4.3}$ & 109.6 & $109.3^{+1.8}_{-2.1}$ & $109.3^{+4.1}_{-3.3}$ \\
2020 & 0.57 & 105.4 & $133.4^{+29.8}_{-43.0}$ & $133.4^{+65.3}_{-48.0}$ & 104.0 & $130.2^{+27.6}_{-37.6}$ & $130.2^{+62.5}_{-40.1}$ \\
\hline
Total &  & 109.6 & $109.1^{+1.9}_{-2.1}$ & $109.1^{+4.3}_{-3.8}$ & 109.6 & $109.2^{+1.6}_{-1.9}$ & $109.2^{+3.1}_{-2.8}$ \\
\hline
\end{tabular}
\noindent\begin{minipage}{\linewidth}
\footnotesize\raggedright
\tablecomments{The C.I.s are statistical only; the separate $5\,\mu$as systematic uncertainty derived below is not included.}
\end{minipage}
\end{table*}

To test the effect of the short-baseline flagging in the geometric modeling, we applied the same geometric modeling to the synthetic data sets with and without the short-baseline flagging at 0.5\,G$\lambda$. \citet{Lu2023} subtracted the visibilities of CLEAN components located farther than $75\,\mu$as from the core peak in the image domain. Because the ring is not resolved in the GMVA-only images (Appendix~\ref{sec:apx-observations}; see also \citealt{Kim2018,EHTMWL2021}), we instead applied the short-baseline flagging, which acts as a spatial high-pass filter that suppresses structures larger than approximately $0.4$\,mas. Table~\ref{tab:synthetic_data_results} summarizes the resulting MP and C.I. for both cases. The MP values show no significant change, differing by at most 1.4\,$\mu$as. The C.I., however, are substantially broader without the short-baseline flagging in every epoch, most severely for the 2020 data set. The stability of the MPs indicates that the short-baseline flagging does not set the recovered diameter, whereas the narrower intervals show that removing jet-dominated short baselines makes the one-component compact models better constrained. The 2020 intervals remain broad even after flagging, reflecting the limited long-baseline sensitivity of the 2020 observations. In what follows we adopt the flagged case, as in the analysis of the real data.

\clearpage

\begin{figure}[t]
\centering
\includegraphics[width=\columnwidth]{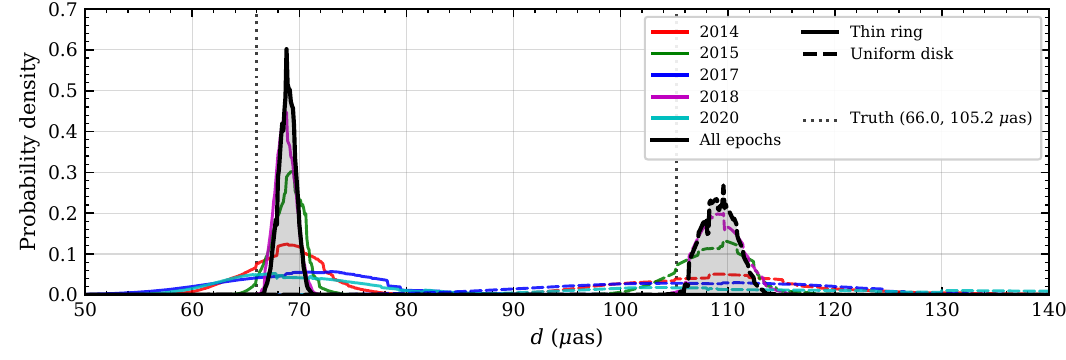}
\caption{PDFs of the diameter $d$ for the thin-ring (solid) and uniform-disk (dashed) models fitted to the synthetic data sets after flagging baselines shorter than $0.5$\,G$\lambda$, colored by epoch. Black curves with gray shading show the joint PDF combining all five epochs. The dotted vertical lines mark the ground-truth diameter, $d = 66\,\mu$as, and the corresponding disk size, $105.2\,\mu$as.}
\label{fig:synth_ring_disk_pdf}
\end{figure}

Figure~\ref{fig:synth_ring_disk_pdf} shows the PDFs obtained by fitting the thin-ring and uniform-disk models to the synthetic data sets after the short-baseline flagging. For each model, the PDFs peak at similar diameters across the five epochs, while their widths differ substantially. The 2018 synthetic data yield the narrowest PDFs, followed by the 2015 and 2014 data sets, whereas the 2017 and 2020 data sets yield broader distributions. For the thin-ring fit, the reference value is the central diameter of the injected thick ring, $d=2r=66\,\mu$as. For the disk fit, we use $105.2\,\mu$as, the disk diameter whose first visibility null matches that of a $66\,\mu$as thin ring. Combining all five epochs, the thin-ring and disk models give MPs of 68.8 and 109.6\,$\mu$as, corresponding to offsets of $+2.8$ and $+4.4$\,$\mu$as from the ground-truth value, respectively. These offsets arise even though the synthetic data and fitting procedure are fully controlled, principally because a finite-width ring plus jet is being represented by idealized one-parameter radial profiles.

\begin{figure*}[t]
\centering
\includegraphics[width=0.9\textwidth]{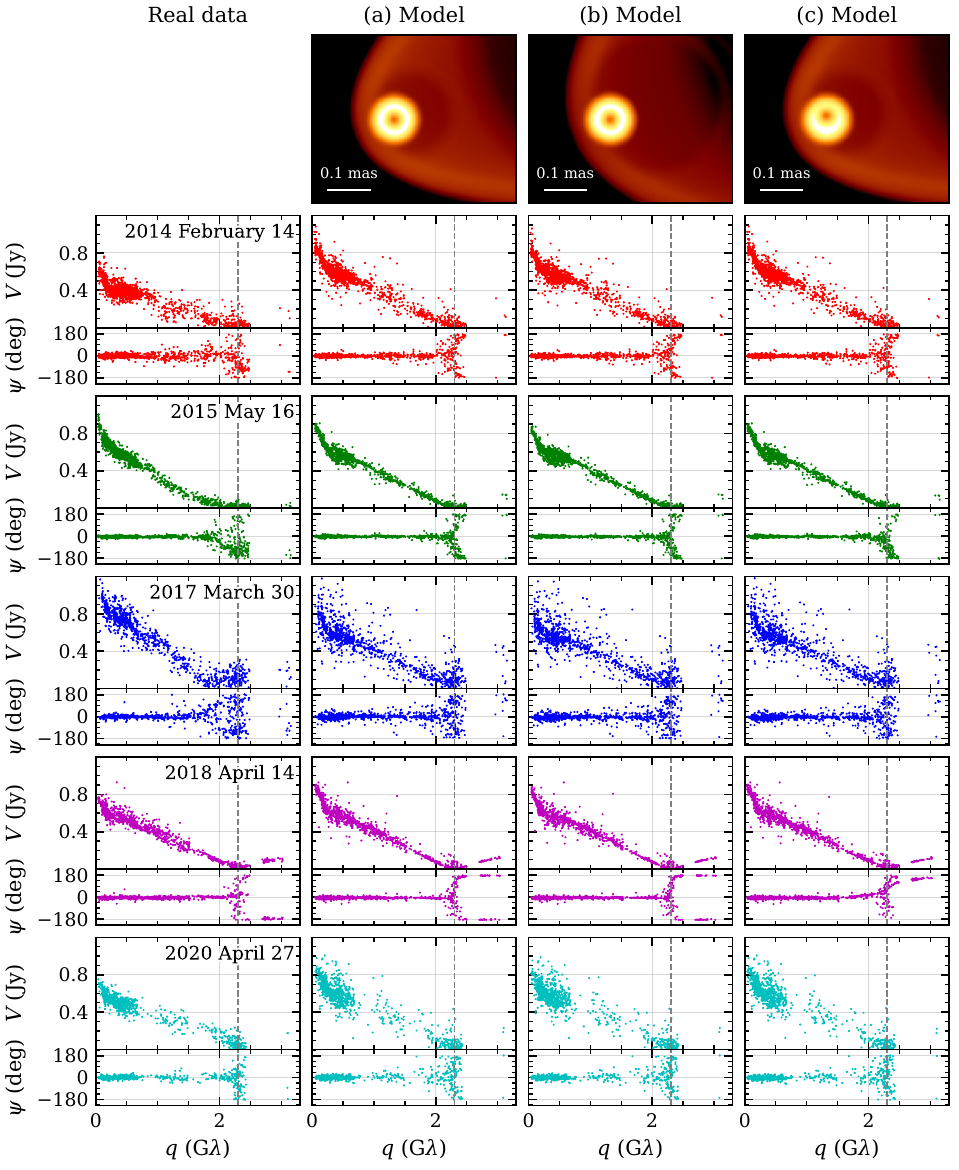}
\caption{Visibility amplitudes (upper part of each panel, linear scale) and phases (lower part) versus $(u,v)$ distance for the real data and for the synthetic data generated from the ground-truth models (a)--(c) of Figure~\ref{fig:synthetic_data}. The top row shows the same blurred ground-truth images on a logarithmic scale. The other rows correspond to 2014, 2015, 2017, 2018, and 2020, from top to bottom. The dashed line marks $q=2.3\,$G$\lambda$.}
\label{fig:synthetic_variants_vis}
\end{figure*}

Because the real source may differ from this ground truth, for example in its jet contribution on the fitted baselines or in the brightness asymmetry of the ring, we repeated the test for two modified ground truths (Figure~\ref{fig:synthetic_data}b,c): a jet whose components have 1.5 times larger radii, and a crescent whose inner disk is displaced by $10\,\mu$as to the north. Figure~\ref{fig:synthetic_variants_vis} shows that the synthetic visibilities of all three ground-truth models broadly reproduce the amplitude decline toward a minimum near $2.3\,$G$\lambda$ and the phase change beyond it seen in the real data. The left column of Figure~\ref{fig:synthetic_variants_vis} shows the real data with the visibility amplitudes on a linear scale. At $q\lesssim0.5\,$G$\lambda$, the comparatively large correlated flux density is dominated by the extended inner jet and varies appreciably among epochs, which motivates excluding these short baselines from the geometric fits. At longer baselines, the amplitudes decline toward minima at $q\simeq1.8$--$2.4\,$G$\lambda$ and then recover, reaching tens to hundreds of mJy near $3\,$G$\lambda$. Table~\ref{tab:synthetic_variants} lists the fitting results. Combining all five epochs, the broader jet gives thin-ring and disk MPs of 68.8 and 108.4\,$\mu$as, and the crescent gives 68.4 and 106.3\,$\mu$as. These correspond to offsets of $2.8$ and $3.2\,\mu$as for the broader jet and $2.4$ and $1.1\,\mu$as for the crescent. We therefore round the largest absolute offset upward and adopt $5\,\mu$as as a conservative recovery systematic error for both models. This term is quoted separately from the statistical C.I.s in Table~\ref{tab:model_stats_real}; it is applied unchanged to the joint fit because it is a shared modeling bias rather than an epoch-independent random error. The test does not sample every possible asymmetric morphology or residual calibration error, so the $5\,\mu$as term should be regarded as the systematic demonstrated by this experiment, not as a complete error budget.

\begin{table*}[t]
\centering
\caption{Geometric Modeling Results for the Synthetic Data Generated from the Modified Ground-Truth Models, with Short-Baseline Flagging}
\label{tab:synthetic_variants}
\begin{tabular}{ccccccc}
\hline\hline
Epoch & \multicolumn{3}{c}{(b) Model} & \multicolumn{3}{c}{(c) Model} \\
\cline{2-4}\cline{5-7}
& \multicolumn{3}{c}{$d$ ($\mu$as)} & \multicolumn{3}{c}{$d$ ($\mu$as)} \\
(yyyy) & MP & 68\% C.I. & 95\% C.I. & MP & 68\% C.I. & 95\% C.I. \\
\hline
\multicolumn{7}{c}{Thin-ring model} \\
\hline
2014 & 68.9 & $68.7^{+3.6}_{-3.8}$ & $68.7^{+7.8}_{-8.7}$ & 68.7 & $68.5^{+3.7}_{-3.4}$ & $68.5^{+7.5}_{-8.3}$ \\
2015 & 69.2 & $68.8^{+1.5}_{-1.3}$ & $68.8^{+2.7}_{-3.1}$ & 68.4 & $68.6^{+1.5}_{-1.3}$ & $68.6^{+2.6}_{-3.2}$ \\
2017 & 72.9 & $70.3^{+7.6}_{-6.6}$ & $70.3^{+18.1}_{-18.6}$ & 72.9 & $70.3^{+7.5}_{-6.9}$ & $70.3^{+19.0}_{-18.6}$ \\
2018 & 68.4 & $68.3^{+0.8}_{-0.9}$ & $68.3^{+1.8}_{-1.5}$ & 66.7 & $67.5^{+1.3}_{-1.1}$ & $67.5^{+2.9}_{-2.0}$ \\
2020 & 67.7 & $71.6^{+7.6}_{-12.3}$ & $71.6^{+101.4}_{-15.1}$ & 65.9 & $71.0^{+8.0}_{-11.7}$ & $71.0^{+101.0}_{-14.7}$ \\
\hline
Total & 68.8 & $68.5^{+0.9}_{-0.7}$ & $68.5^{+1.5}_{-1.4}$ & 68.4 & $67.9^{+0.9}_{-1.4}$ & $67.9^{+2.0}_{-1.8}$ \\
\hline
\multicolumn{7}{c}{Uniform-disk model} \\
\hline
2014 & 108.7 & $109.1^{+7.3}_{-11.6}$ & $109.1^{+28.1}_{-20.4}$ & 108.3 & $108.8^{+7.3}_{-10.8}$ & $108.8^{+27.8}_{-19.6}$ \\
2015 & 109.6 & $108.3^{+3.3}_{-3.1}$ & $108.3^{+5.9}_{-7.5}$ & 108.9 & $107.9^{+3.6}_{-2.8}$ & $107.9^{+5.6}_{-7.5}$ \\
2017 & 110.9 & $106.1^{+13.5}_{-12.1}$ & $106.1^{+24.0}_{-27.2}$ & 110.9 & $106.1^{+13.4}_{-12.5}$ & $106.1^{+25.2}_{-27.0}$ \\
2018 & 108.4 & $108.8^{+1.3}_{-2.3}$ & $108.8^{+4.2}_{-2.8}$ & 106.2 & $107.2^{+1.9}_{-2.6}$ & $107.2^{+8.2}_{-3.2}$ \\
2020 & 103.9 & $131.1^{+29.4}_{-38.4}$ & $131.1^{+61.5}_{-40.8}$ & 103.4 & $132.1^{+29.2}_{-39.8}$ & $132.1^{+59.8}_{-42.3}$ \\
\hline
Total & 108.4 & $108.6^{+1.3}_{-1.8}$ & $108.6^{+3.3}_{-2.6}$ & 106.3 & $107.0^{+2.0}_{-1.8}$ & $107.0^{+3.8}_{-2.7}$ \\
\hline
\end{tabular}
\noindent\begin{minipage}{\linewidth}
\footnotesize\raggedright
\tablecomments{The model flux density is fixed at 0.57\,Jy in all fits. The C.I.s are statistical only.}
\end{minipage}
\end{table*}

\clearpage
\bibliography{M87}{}
\bibliographystyle{aasjournal}
\end{document}